\documentclass[%
 aip,
 amsmath,amssymb,
 reprint,%
]{revtex4-1}

\usepackage{graphicx}
\usepackage{dcolumn}
\usepackage{bm}
\usepackage{subfigure} 
\usepackage[utf8]{inputenc}
\usepackage[T1]{fontenc}
\usepackage{mathptmx}
\usepackage{etoolbox}

\usepackage{color,soul}
\usepackage{ulem}

\makeatletter\def\@email#1#2{%
 \endgroup
 \patchcmd{\titleblock@produce}
  {\frontmatter@RRAPformat}
  {\frontmatter@RRAPformat{\produce@RRAP{*#1\href{mailto:#2}{#2}}}\frontmatter@RRAPformat}
  {}{}
}%
\makeatother
\begin{document}

\preprint{AIP/Iwamatsu2025}

\title[Liquid menisci in narrow slits]{
Theoretical study of liquid menisci in narrow slits: Effect of disjoining pressure and implication for nanofluidics
}
\author{Masao Iwamatsu}
 \email{iwamatm@tcu.ac.jp}
\affiliation{ 
Tokyo City University, Setagaya-ku, Tokyo 158-8557, Japan
}%


\date{\today}

\begin{abstract}
The behavior of a liquid meniscus inside narrow slits dictates their transport capability, a phenomenon directly relevant to nanofluidics in nanoscale slits and capillaries. Classically, macroscopic physics dictates that only hydrophilic (or lyophilic) capillaries can drive spontaneous wicking or imbibition without external work. In this study, using a simple disjoining pressure model, we demonstrate that disjoining pressure plays a dominant role in meniscus formation and fluid pressure within nanoscale channels. Crucially, disjoining pressure can induce hydrophilic-like behavior in hydrophobic (or lyophobic) slits. Consequently, a hydrophobic slit can sustain negative pressure and facilitate spontaneous imbibition once the slit width scales down to the nanometer level. These findings provide key insights for the advancement of nanofluidics in sub-micron geometries.
\end{abstract}

\maketitle

%

\section{Introduction}
Thermodynamics and fluid dynamics of nanoscale-confined fluids have attracted considerable attention owing their central role in a wide range of applications, from biology to nanotechnology~\cite{Rauscher2008,vanHonschoten2010,Sun2020,Kavokine2021,You2022,Li2025}. Advances in nanofabrication have enabled the fabrication of capillaries and slits with atomic-scale precision~\cite{Majumder2005,Holt2006,Radha2016,Yang2020}, accompanied by experimental techniques that now allow increasingly precise manipulation and characterization of fluids under nanoscale confinement.

Theoretical and experimental studies have shown that the continuum framework of thermodynamics and fluid mechanics remains applicable at the nanoscale, provided that confinement-induced effects are properly incorporated~\cite{Berg2010a,Haneveld2008,Joly2011,Kannam2013,Oyarzua2015,Xie2018,Heiranian2022,Lerdon2026}.  In particular, fluid-wall interactions, represented by the disjoining pressure (DJP), have been recognized as an essential contribution to both the equilibrium thermodynamics~\cite{Wang2025} and the transport properties of fluids confined in nanocapillaries and nanoslits~\cite{Radha2016,Gravelle2016,Zou2021,Zhou2024}.

In our recent study~\cite{Iwamatsu2026}, we demonstrated, using a theoretical model based on a simplified DJP model~\cite{Pekker2022}, that nanoscale droplets on a substrate exhibit smaller contact angles than their macroscale counterparts. In particular, the DJP can reduce the contact angle from above 90$^{\circ}$ to below 90$^{\circ}$. Furthermore, even on non-wetting (NW) substrates that cannot support a macroscale sessile droplet, a nanoscale sessile droplet can be supported by the action of the DJP.  These results indicate that the apparent wettability of a substrate, as characterized by the contact angle, can depend on the droplet size.

Therefore, a substrate that exhibits hydrophobic character at the macroscale could exhibit hydrophilic character at the nanoscale.  Consequently, a hydrophobic slit whose walls are composed of two hydrophobic substrates may act as a hydrophilic slit as the slit width decreases down to the nanoscale.  Under such conditions, a hydrophobic slit that does not admit spontaneous fluid flaw at the macroscale may admit it at the nanoscale.

Recent transport experiments in hydrophobic carbon nanotubes~\cite{Majumder2005,Holt2006} and graphene nanoslits~\cite{Radha2016} have demonstrated ultra-fast water flow. The origin of this enhanced flow has been attributed mainly to a high slip velocity or a large slip length at the wall~\cite{Joly2011,Xie2018,Heiranian2022}, although substantial scatter in the magnitude of the slip length has been reported~\cite{Kannam2013}.  On the other hand, the driving pressure of capillary flow has long been attributed to the classical Laplace pressure, which is determined by the surface tension and the macroscopic contact angle or the liquid meniscus shape. Recently, the disjoining pressure (DJP) has begun to be recognized~\cite{vanHonschoten2010,Radha2016,Neek-Amal2018,Zou2021,Keerthi2021,Zhou2024} as an additional, or even primary, contribution to the driving force at the nanoscale.  However, an integrated analysis of the effects of the DJP on both the driving pressure and the meniscus shape (or contact angle)~\cite{Iwamatsu2026} has not yet been conducted.

Herein, we investigate the influence of the DJP on a liquid meniscus and on the pressure of a liquid confined in a narrow slit on a equal footing. Because such liquid menisci play a key role in nanoscale fluid transport~\cite{Wheeler2008,Vincent2016,Radha2016}, clarifying the effect of the DJP is essential for a quantitative description of transport in confined fluids.   Since we employ the mesoscopic concept of the DJP, we restrict ourselves to the nanoscale problem and do not address the smaller angstrom scale~\cite{Kavokine2021,You2022}.  Furthermore, we omit direct discussion of transport properties or hydrodynamics, as they are affected by a myriad of factors~\cite{vanHonschoten2010,Sun2020,Kavokine2021,You2022,Li2025,Lerdon2026}.

The organization of this present paper is as follows: We consider a strictly two-dimensional system of a liquid confined within a slit.  First, we summarize the classical picture of a liquid meniscus in equilibrium with its vapor in a slit.  Then, in Section~\ref{sec:sec2}, we apply the augmented Young-Laplace (AYL) equation incorporating the DJP effect-which was previously used to discuss droplet shape~\cite{Iwamatsu2026}-to the meniscus problem in a slit.     In Section \ref{sec:sec3} we incorporate the simple DJP model used in previously work~\cite{Pekker2022,Iwamatsu2026} into the formulation established in section \ref{sec:sec2} to calculate the effect of the DJP on the pressure and meniscus shape in slits.  Finally, the results are summarized, and perspectives on applications to nanofluidic devices are provided in Section \ref{sec:sec4}.

\section{\label{sec:sec2}Meniscus shape and disjoining pressure}

\begin{figure}[htbp]
\begin{center}
\includegraphics[width=0.7\linewidth]{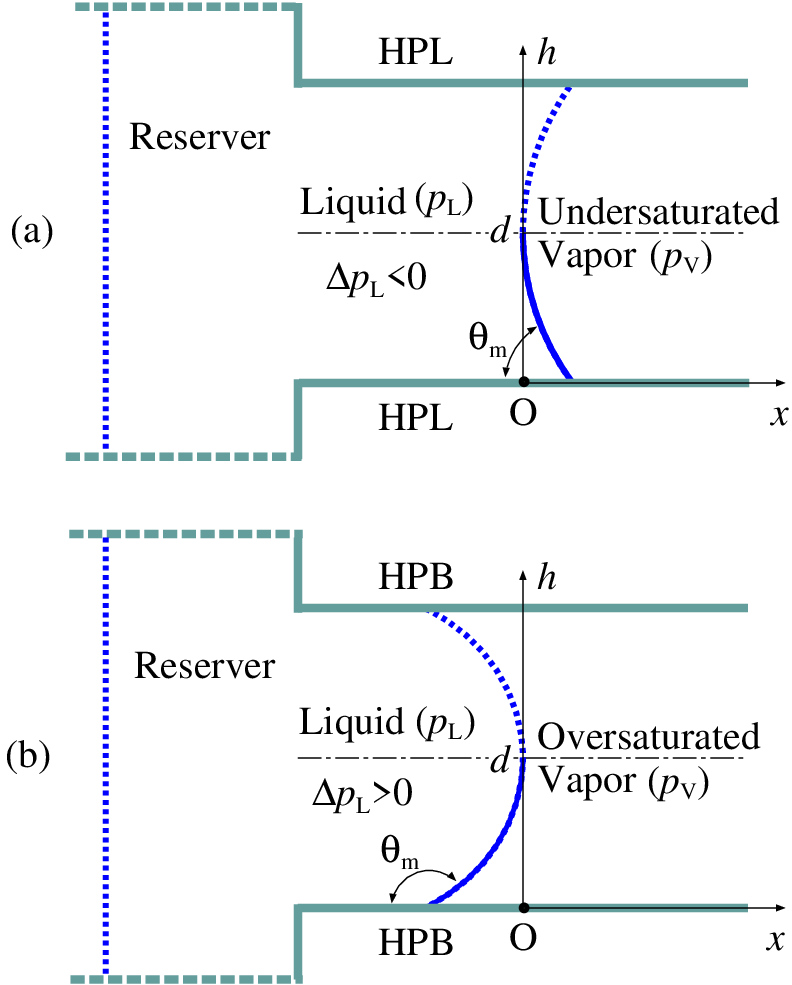}
\end{center}
\caption{
Macroscopic schematic of liquid menisci inside slits of width $2d$: (a) a concave meniscus in a hydrophilic (HPL) slit and (b) a convex meniscus in a hydrophobic (HPB) slit. In (a), the liquid column at pressure $p_{\rm L}$ connects to a reservoir filled with a fluid at bulk liquid-vapor coexistence on the left and contacts undersaturated vapor at pressure $p_{\rm V}$. Here, the relative liquid pressure $\Delta p_{\rm L}=p_{\rm L}-p_{\rm V}$ is negative, yielding a concave meniscus with a contact angle $\theta_{\rm m} < 90^{\circ}$, which occurs only in HPL slits. In (b), the liquid column contacts oversaturated vapor, resulting in a positive $\Delta p_{\rm L}$ and a convex meniscus with $\theta_{\rm m} > 90^{\circ}$, which occurs only in HPB slits.
}
\label{fig:1}
\end{figure}

Figure \ref{fig:1} depicts a macroscopic schematic of a liquid meniscus with surface tension $\gamma$ inside a slit. When a liquid at pressure $p_{\rm L}$ contacts undersaturated vapor at pressure $p_{\rm V}$ (Fig.~\ref{fig:1}(a)), the relative liquid pressure $\Delta p_{\rm L}=p_{\rm L}-p_{\rm V}$ becomes negative ($\Delta p_{\rm L}<0$). This yields a concave meniscus with a macroscopic contact angle $\theta_{\rm m}$ smaller than $90^{\circ}$. Consequently, the configuration in Fig.~\ref{fig:1}(a) requires hydrophilic (HPL) slit walls. In this scenario, the capillary column draws liquid from the reservoir filled with a fluid at bulk liquid-vapor coexistence, causing the liquid to invade the slit via wicking or capillary imbibition~\cite{Wheeler2008,Berg2010a,Vincent2016}.

On the other hand, when the liquid contacts oversaturated vapor (Fig.~\ref{fig:1}(b)), the relative liquid pressure is positive ($\Delta p_{\rm L}>0$), yielding a convex meniscus with a contact angle $\theta_{\rm m}$ larger than $90^{\circ}$. This configuration occurs only within hydrophobic (HPB) slit walls. In this case, the liquid column is pushed back toward the reservoir, and vapor rather than liquid invades the slit, a process termed dewetting or drying.

Usually, the vapor in the slit can be approximated as an ideal gas, and the relative liquid pressure $\Delta p_{\rm L}$ is given by the classical Kelvin equation~\cite{Berg2010a}:
\begin{equation}
\Delta p_{\rm L} =-\frac{RT}{v_{\rm m}}\ln \frac{p_{\rm sat}}{p_{\rm V}},
\label{eq:B1}
\end{equation}
where $v_{\rm m}$ is the molar volume of the liquid, $p_{\rm sat}$ is the saturated vapor pressure at temperature $T$, and $R$ is the gas constant. The vapor is oversaturated when $p_{\rm V}/p_{\rm sat}>1$, resulting in a positive relative liquid pressure ($\Delta p_{\rm L}>0$), whereas it is undersaturated when $p_{\rm V}/p_{\rm sat}<1$, yielding $\Delta p_{\rm L}<0$.

Macroscopically, the contribution of disjoining pressure (DJP) to the liquid pressure is neglected. Thus, the relative pressure $\Delta p_{\rm L}$ is identified with the Laplace pressure via the Laplace formula~\cite{vanHonschoten2010,Berg2010a}:
\begin{equation}
\Delta p_{\rm L}=-\frac{\gamma \cos\theta_{\rm m}}{d},
\label{eq:B1x}
\end{equation}
where $\theta_{\rm m}$ is the macroscopic contact angle, and the meniscus radius is $r=d/\cos\theta_{\rm m}$ (Fig.~\ref{fig:1}). Consequently, supporting a negative liquid pressure ($\Delta p_{\rm L}<0$) requires hydrophilic (HPL) slit walls with $\theta_{\rm m}<90^{\circ}$ [Fig.~\ref{fig:1}(a)].

At the nanoscale, however, the DJP comes into play. The liquid pressure $\Delta p_{\rm L}$ is then governed not simply by Eq.~(\ref{eq:B1x}), but by a combination of the direct DJP contribution and its indirect effect on the Laplace pressure. This indirect effect manifests through a reduced nanoscopic contact angle $\theta$ ($\theta<\theta_{\rm m}$) replacing $\theta_{\rm m}$~\cite{Iwamatsu2026}.

Therefore, contrary to the macroscopic prediction in Fig.~\ref{fig:1}(a), a negative pressure ($\Delta p_{\rm L}<0$) could be realized even within a HPB slit with $\theta_{\rm m}>90^{\circ}$. Similarly, the macroscopic behavior for the HPB slit in Fig.~\ref{fig:1}(b) is expected to be modified by nanoscale DJP effects as well.

To incorporate DJP effects, we follow a previous study on droplet menisci~\cite{Iwamatsu2026} and adopt the augmented Young-Laplace (AYL) equation derived from the free-energy functional~\cite{Starov2009}. We consider a liquid confined in a slit of width $2d$ bounded by two identical, flat, and infinite walls (Fig.~\ref{fig:1}). The lower wall lies along the $x$-axis, and the meniscus profile $h(x)$ is centered at $x=0$, where it reaches the slit centerline at $h(0)=d$. Due to mirror symmetry about $h=d$, we restrict our analysis to the lower half of the bridge-shaped meniscus.

The fluid-wall interaction potential $V(h;d)$ per unit fluid volume at height $h$ within the two substrates is given by superposing the contributions from the lower and upper walls:
\begin{equation}
V(h;d)=V_{\rm w}(h)+V_{\rm w}(2d-h),
\label{eq:B2}
\end{equation}
where $V_{\rm w}$ represents the interaction between the fluid and an individual wall. Similarly, the total DJP is given by
\begin{equation}
\Pi(h;d)=\Pi_{\rm w}(h)-\Pi_{\rm w}(2d-h),
\label{eq:B3}
\end{equation}
where $\Pi_{\rm w}$ represents the DJP from a single wall. Both quantities implicitly depend on the slit width $2d$. The potential $V(h;d)$ and the DJP $\Pi(h;d)$ are related via
\begin{equation}
V(h;d)=\int_{h}^{\infty}\Pi\left(z;d\right)dz,
\label{eq:B4}
\end{equation}
which implies $\Pi(h;d)=-dV/dh$. An analogous relation holds between $V_{\rm w}(h)$ and $\Pi_{\rm w}(h)$.

At the slit centerline ($h=d$), the contributions from the upper and lower walls cancel exactly. Thus, Eq.~(\ref{eq:B3}) yields
\begin{equation}
\Pi(d;d)=0,
\label{eq:B5}
\end{equation}
meaning that the DJP vanishes at the midplane.

In a previous study~\cite{Iwamatsu2026}, we derived the AYL equation for a sessile droplet on a substrate by minimizing the free-energy functional. The same governing equation applies to both HPL and HPB slits~\cite{Pekker2022,Pekker2024,Iwamatsu2026} and is expressed as
\begin{equation}
\frac{\gamma h_{xx}}{\left(1+h_{x}^{2}\right)^{3/2}}+\Pi(h;d)=-\Delta p_{\rm L},
\label{eq:B6}
\end{equation}
where $h_{x}=dh/dx$, $h_{xx}=d^{2}h/dx^{2}$, and $\Delta p_{\rm L}=p_{\rm L}-p_{\rm V}$ is the relative liquid pressure determined by the vapor saturation level via Eq.~(\ref{eq:B1}).

In deriving Eq.~(\ref{eq:B6}), we have assumed that the pressure $\Delta p_{\rm L}$ is constant and uniform. Therefore, the meniscus derived from Eq.~(\ref{eq:B6}) represents an equilibrium capillary liquid bridge spanned between the upper and lower walls, rather than the exact meniscus of the liquid column shown in Fig.~\ref{fig:1}. In fact, the liquid pressures at the right curved meniscus and the left flat meniscus in  Fig.~\ref{fig:1} are different; thus, $\Delta p_{\rm L}$ cannot be strictly uniform. Consequently, the liquid column is not in true equilibrium and will move either to the right (intrusion) or left (extrusion). Mathematically, such a dynamic liquid column cannot be rigorously treated using an equilibrium formula like Eq.~(\ref{eq:B6}). Nevertheless, assuming that the liquid column is sufficiently long, the liquid pressure can be considered approximately constant near each meniscus. Under this approximation, Eq.~(\ref{eq:B6}) can be applied to describe the meniscus of the liquid column in Fig.~\ref{fig:1}. To avoid confusion, we employ the term "equilibrium," which in this context physically implies a "quasi-equilibrium" state.

Equation (\ref{eq:B6}) indicates that the constant excess pressure $\Delta p_{\rm L}$ balances the sum of the Laplace pressure (first term) and the DJP (second term). As $x\rightarrow +\infty$, the meniscus transitions into a uniform wetting film of equilibrium thickness $h=h_{\infty}$, where $h_{x}=h_{xx}=0$. Consequently, Eq.~(\ref{eq:B6}) reduces to~\cite{Pekker2022,Iwamatsu2026}
\begin{equation}
\Delta p_{\rm L}=-\Pi\left(h_{\infty};d\right).
\label{eq:B7}
\end{equation}

The local curvature $\kappa=\kappa(h)$ and the local meniscus radius $r=r(h)$ are functions of the height $h(x)$ and satisfy
\begin{equation}
\frac{\gamma h_{xx}}{\left(1+h_{x}^{2}\right)^{3/2}}=-\gamma\kappa=-\frac{\gamma}{r}.
\label{eq:B8}
\end{equation}
Thus, Eq.~(\ref{eq:B6}) can be rewritten as
\begin{equation}
\frac{\gamma}{r}-\Pi(h;d)=\Delta p_{\rm L},
\label{eq:B9}
\end{equation}
which states that the total liquid pressure $\Delta p_{\rm L}$ remains constant along the meniscus, balanced by the classical Laplace pressure $\gamma /r$ and the DJP contribution $-\Pi(h;d)$. Equation (\ref{eq:B9}) serves as the basis for discussing DJP effects on the meniscus morphology in Sec.~\ref{sec:sec3}.

The macroscopic Young-Laplace equation (\ref{eq:B1x}) is recovered from the AYL equation (\ref{eq:B6}) when $\Pi(h;d)=0$. In this case, the meniscus radius is uniform and given by
\begin{equation}
r=\frac{\gamma}{\Delta p_{\rm L}}.
\label{eq:B10}
\end{equation}
In undersaturated vapor, Eq.~(\ref{eq:B1}) dictates that $\Delta p_{\rm L} < 0$, leading to a negative radius ($r<0$) that represents the concave meniscus shown in Fig.~\ref{fig:1}(a). Conversely, in oversaturated vapor, $\Delta p_{\rm L}>0$ yields a positive radius ($r>0$), representing the convex meniscus shown in Fig.~\ref{fig:1}(b).

Equation (\ref{eq:B6}) can be integrated analytically once~\cite{Starov2009}, yielding
\begin{equation}
\left(\frac{dh}{dx}\right)^2=\frac{2\gamma L(h;d)-L(h;d)^2}{\left(\gamma-L(h;d)\right)^2},
\label{eq:B11}
\end{equation}
which determines the meniscus profile~\cite{Iwamatsu2026}. Here, the thermodynamic potential $L(h;d)$ is defined as~\cite{Starov2009}
\begin{equation}
L(h;d)=-\Delta p_{\rm L}\left(h-h_{\infty}\right)+\left(V(h;d)-V\left(h_{\infty};d\right)\right).
\label{eq:B12}
\end{equation}

The boundary conditions for the bridge-shaped configuration are given by
\begin{equation}
\begin{split}
\frac{dh}{dx} \rightarrow \pm\infty \quad \text{and} \quad h \rightarrow d \quad \text{as} \quad x \rightarrow 0, \\
\frac{dh}{dx} \rightarrow 0 \quad \text{and} \quad h \rightarrow h_{\infty} \quad \text{as} \quad x \rightarrow +\infty,
\end{split}
\label{eq:B13}
\end{equation}
where the wetting film thickness $h_{\infty}$ is determined from Eq.~(\ref{eq:B7}) for a given slit width $2d$ and liquid pressure $\Delta p_{\rm L}$ [or vapor pressure $p_{\rm V}$ via Eq.~(\ref{eq:B1})]. The plus and minus signs in the first condition correspond to a convex meniscus on a hydrophobic wall and a concave meniscus on a hydrophilic wall, respectively. 

While the second boundary condition in Eq.~(\ref{eq:B13}) is automatically satisfied by the definition of $L(h;d)$ in Eq.~(\ref{eq:B12}) since $L\left(h_{\infty};d\right)=0$, the first boundary condition determines the equilibrium slit width $2d$ via Eq.~(\ref{eq:B11}) through
\begin{equation}
L(d;d)=\gamma.
\label{eq:B14}
\end{equation}
Therefore, for a given surface tension $\gamma$ and slit width $2d$, a bridge-shaped meniscus can form only at a specific liquid pressure $\Delta p_{\rm L}$ or a corresponding vapor saturation level $p_{\rm V}/p_{\rm sat}$.

\section{\label{sec:sec3}Pressure and morphology of a meniscus in a slit using a simple disjoining pressure model}

To study the pressure and morphology of a liquid meniscus in a slit, we employ a simple disjoining pressure (DJP) model ~\cite{Pekker2022,Pekker2024,Iwamatsu2026} consisting of a repulsive part with a power-law exponent $m$ and a van der Waals-type attractive part with a power-law exponent $n$:
\begin{equation}
\Pi_{\rm w}(h)=\chi\left(\left(\frac{h^{*}}{h}\right)^m-\left(\frac{h^{*}}{h}\right)^n\right),
\label{eq:B15}
\end{equation}
where $h^{*}$ characterizes the wetting film thickness and $\chi$ is the DJP strength. In this work, we fix $m=9$ and $n=3$ to mimic the Lennard-Jones-type dispersion force~\cite{Pekker2022,Iwamatsu2026}. The corresponding surface potential is derived from Eq.~(\ref{eq:B4}) as
\begin{equation}
V_{\rm w}(h)=\chi\left(\frac{h^{*}}{m-1}\left(\frac{h^{*}}{h}\right)^{m-1} -\frac{h^{*}}{n-1}\left(\frac{h^{*}}{h}\right)^{n-1} \right).
\label{eq:B16}
\end{equation}

Following previous works~\cite{Pekker2022,Pekker2024,Iwamatsu2026}, we introduce the non-dimensionalized variables $X$, $H$, $D$, and $P_{\rm L}$ to replace $x$, $h$, $d$, and $\Delta p_{\rm L}$:
\begin{equation}
x = \sqrt{\frac{\gamma h^{*}}{\chi}}X,\;\;\;h=h^{*}H,\;\;\;d=h^{*}D,\;\;\;\Delta p_{\rm L}=\chi P_{\rm L}.
\label{eq:B17}
\end{equation}
The wall wettability is then characterized by a single parameter $\alpha$, defined as
\begin{equation}
\alpha=\frac{\chi h^{*}}{\gamma},
\label{eq:B18}
\end{equation}
which we refer to as the DJP strength parameter. Since the wetting film thickness $h^{*}$ is on the order of $1$~nm~\cite{Boinovich2011,Iwamatsu2026}, the scaled length $H$ approximately represents the meniscus height in nanometers.

The macroscopic contact angle $\theta_{\rm m}$ of a sessile droplet on a single wall represents the wall wettability and can be calculated using the formula~\cite{Rauscher2008}
\begin{equation}
\cos\theta_{\rm m}=1+\frac{V_{\rm w}\left(h^{*}\right)}{\gamma},
\label{eq:B19}
\end{equation}
where $V_{\rm w}\left(h^{*}\right)$ is the surface potential $V_{\rm w}(h)$ in Eq.~(\ref{eq:B16}) evaluated at the wetting film height $h=h^{*}$~\cite{Iwamatsu2026}. Equations~(\ref{eq:B16}) and (\ref{eq:B19}) lead to~\cite{Pekker2022,Iwamatsu2026}
\begin{equation}
\cos\theta_{\rm m}= 1-\alpha\frac{(m-n)}{(m-1)(n-1)}.
\label{eq:B20}
\end{equation} 
The wall is hydrophilic (HPL) with $0^{\circ} \le\theta_{\rm m}\le 90^{\circ}$ when $0\le\alpha\le (m-1)(n-1)/(m-n)$, hydrophobic (HPB) with $90^{\circ}\le \theta_{\rm m}\le 180^{\circ}$ when $(m-1)(n-1)/(m-n)\le\alpha\le 2(m-1)(n-1)/(m-n)$, and non-wetting (NW) with only a wetting film when $2(m-1)(n-1)/(m-n)\le\alpha$.

\begin{figure}[htbp]
\begin{center}
\includegraphics[width=1.0\linewidth]{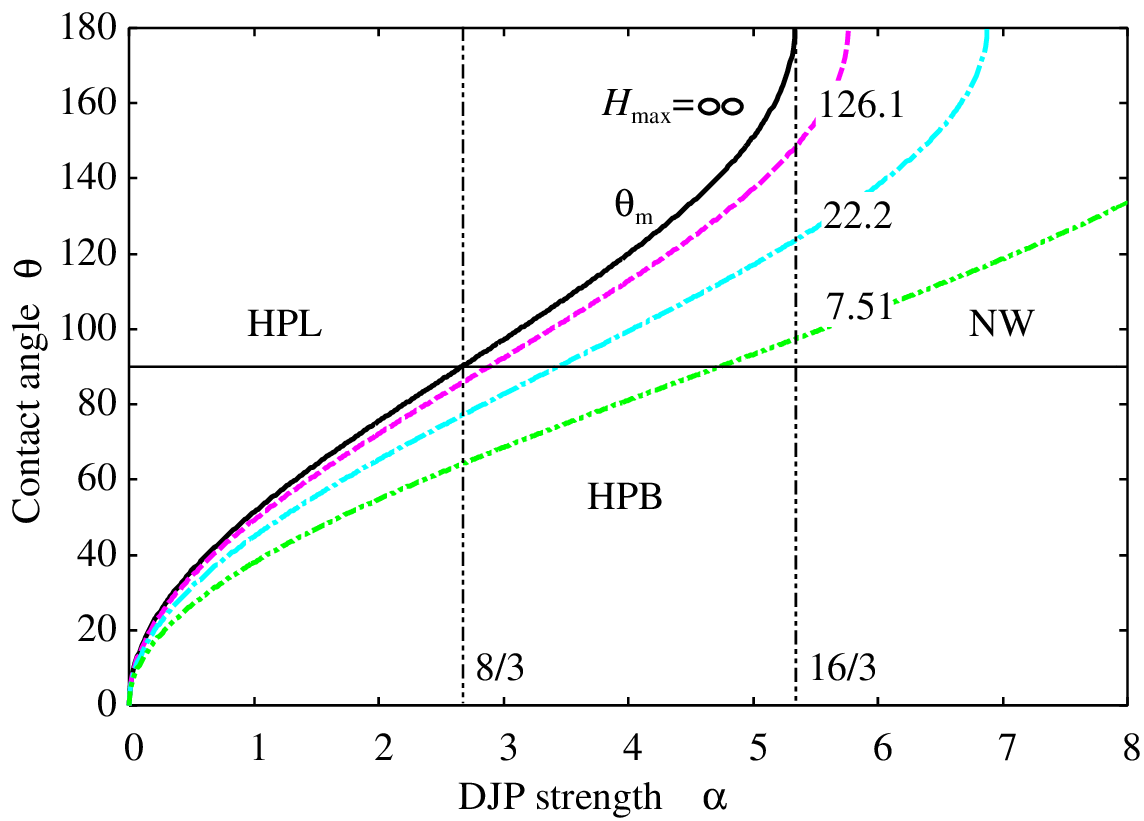}
\end{center}
\caption{
Macroscopic contact angle $\theta_{\rm m}$ from Eq.~(\ref{eq:B20}) and numerically calculated~\cite{Iwamatsu2026} contact angles $\theta$ of smaller droplets with heights $H_{\rm max}=126.1$, $22.2$, and $7.51$ defined by Eq.~(\ref{eq:B17}) as a function of the DJP strength parameter $\alpha$. Hydrophilicity (HPL) and hydrophobicity (HPB) transition occurs at the critical strength $\alpha=8/3 \approx 2.67$, and a non-wetting (NW) state with only a uniform wetting film appears when $\alpha \ge 16/3 \approx 5.33$. A substrate that is macroscopically HPB ($\theta_{\rm m}>90^{\circ}$) can act as HPL ($\theta<90^{\circ}$) for smaller nanoscale droplets.
}
\label{fig:2}
\end{figure}

Figure~\ref{fig:2} shows the macroscopic contact angle $\theta_{\rm m}$ calculated from Eq.~(\ref{eq:B20}) as a function of the DJP strength $\alpha$ for $m=9$ and $n=3$~\cite{Pekker2022,Pekker2024,Iwamatsu2026}. We also plot the numerically calculated contact angles of smaller sessile droplets with scaled heights $H_{\rm max}=126.1$, $22.2$, and $7.51$ defined by Eq.~(\ref{eq:B17})~\cite{Iwamatsu2026}. A smaller sessile droplet can form even on a NW substrate with $\alpha \ge 16/3$. Furthermore, smaller droplets exhibit smaller contact angles. Consequently, macroscopically HPB and NW walls can act as HPL walls for smaller nanoscale droplets, as discussed in a previous work~\cite{Iwamatsu2026}.

Using the scaling in Eq.~(\ref{eq:B17}), the non-dimensional equation corresponding to Eq.~(\ref{eq:B11}) is written as~\cite{Pekker2022,Iwamatsu2026}
\begin{equation}
\left(\frac{dH}{dX}\right)^2=\frac{B(H;D)-\alpha\left(\frac{1}{2}B(H;D)\right)^2}{\left(1-\frac{1}{2}\alpha B(H;D)\right)^2},
\label{eq:B21}
\end{equation}
where
\begin{equation}
B(H;D) = B_{\rm w}\left(H; H_{\infty}\right)+B_{\rm w}\left(2D-H; 2D-H_{\infty}\right),
\label{eq:B22}
\end{equation}
with
\begin{eqnarray}
B_{\rm w}\left(H; H_{\infty}\right) &=& 2\left[ H\left(\frac{1}{H_{\infty}^m}-\frac{1}{H_{\infty}^n}\right) \right.
\nonumber \\
&+& \frac{1}{(m-1)H^{m-1}}-\frac{1}{(n-1)H^{n-1}} 
\nonumber \\
&-&\left.\frac{m}{(m-1)H_{\infty}^{m-1}}+\frac{n}{(n-1)H_{\infty}^{n-1}}\right].
\label{eq:B23}
\end{eqnarray}
The non-dimensional free energy $B(H;D)$ in Eq.~(\ref{eq:B22}) is related to the free energy $L(h;d)$ in Eq.~(\ref{eq:B12}) by~\cite{Iwamatsu2026}
\begin{equation}
L(h;d)=\frac{1}{2}(\chi h^{*})B\left(\frac{h}{h^{*}},\frac{d}{h^{*}}\right),
\label{eq:B24}
\end{equation}
where $H_{\infty}=h_{\infty}/h^{*}$.

The non-dimensional pressure $P_{\rm L}$ defined in Eq.~(\ref{eq:B17}) is derived from Eqs.~(\ref{eq:B3}), (\ref{eq:B7}), and (\ref{eq:B15}) as
\begin{equation}
P_{\rm L}=-\left(\frac{1}{H_{\infty}^{m}}-\frac{1}{H_{\infty}^{n}}\right)
+\left(\frac{1}{\left(2D-H_{\infty}\right)^{m}}-\frac{1}{\left(2D-H_{\infty}\right)^{n}}\right).
\label{eq:B25}
\end{equation}
This equation implicitly determines the wetting film thickness $H_{\infty}$ from the liquid pressure $P_{\rm L}$, or the vapor saturation level $p_{\rm V}/p_{\rm sat}$ via Eq.~(\ref{eq:B1}).

Following previous studies~\cite{Pekker2022,Pekker2024,Iwamatsu2026}, we introduce a small parameter $\varepsilon$ ($|\varepsilon |\ll 1$), referred to as the wetting film parameter, defined by
\begin{equation}
H_{\infty}=1+\varepsilon.
\label{eq:B26}
\end{equation}
The liquid pressure $P_{\rm L}$ is then determined by $\varepsilon$, or vice versa. Specifically, Eq.~(\ref{eq:B25}) is approximated as
\begin{equation}
P_{\rm L}\simeq (n-m)\varepsilon+\frac{1}{\left(2D\right)^{n}}.
\label{eq:B27}
\end{equation}
Consequently, the pressure is negative ($P_{\rm L}<0$) for $\varepsilon<\varepsilon_{0}(D)$ and positive ($P_{\rm L}>0$) for $\varepsilon>\varepsilon_{0}(D)$, where
\begin{equation}
\varepsilon_{0}(D)\simeq\frac{1}{\left(m-n\right)\left(2D\right)^{n}} > 0.
\label{eq:B28}
\end{equation}
Note that $\varepsilon_{0}(D)\sim 1/(m-n)D^{n}$ is positive because $m>n$ and very close to zero for a wide slit ($D\gg 1$).

\begin{figure}[htbp]
\begin{center}
\includegraphics[width=1.0\linewidth]{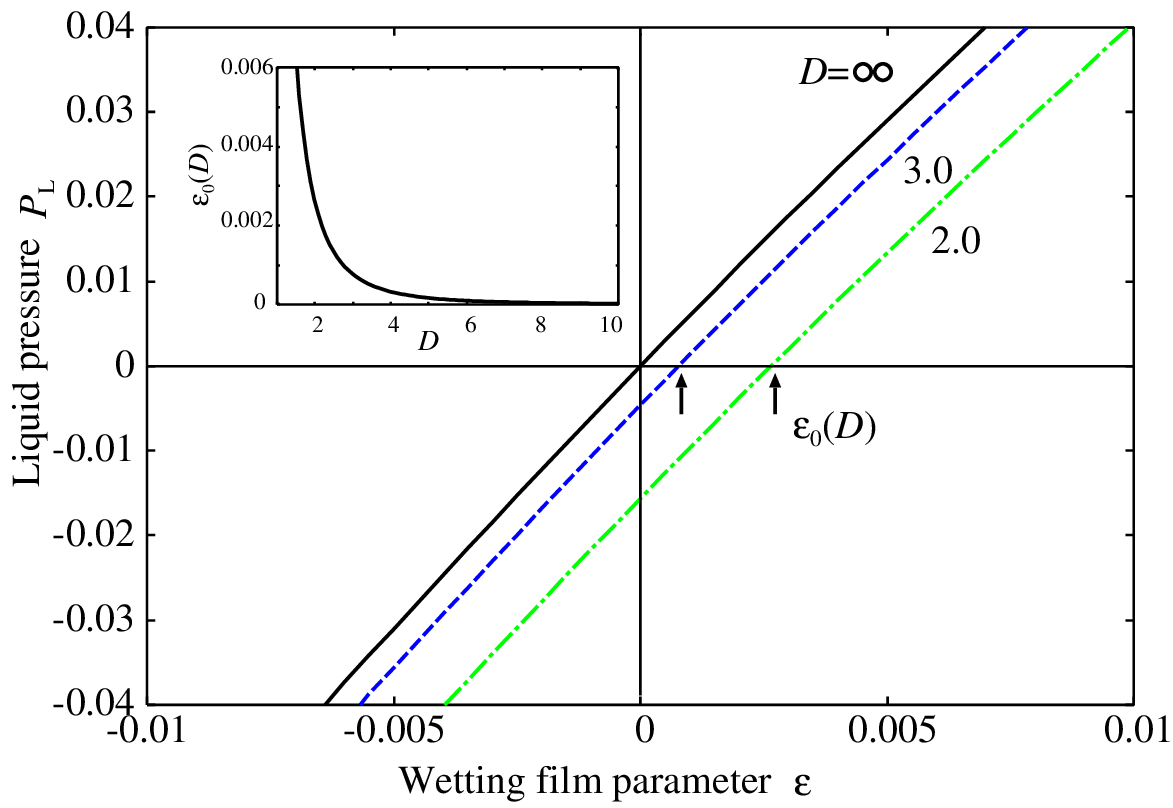}
\end{center}
\caption{
Liquid pressure $P_{\rm L}$ as a function of the wetting film parameter $\varepsilon$ for half-slit widths $D=\infty$, $3.0$, and $2.0$. The inset plots the zero $\varepsilon_{0}(D)$ at $P_{\rm L}=0$ as a function of $D$. The pressure is negative ($P_{\rm L}\le 0$) and the vapor is undersaturated via Eq.~(\ref{eq:B1}) for $\varepsilon\le \varepsilon_{0}(D)$, whereas it is positive ($P_{\rm L}\ge 0$) and the vapor is oversaturated for $\varepsilon\ge \varepsilon_{0}(D)$. Note that $\varepsilon_{0}(D)\rightarrow 0$ as $D\rightarrow\infty$.
}.
\label{fig:3}
\end{figure}

Figure~\ref{fig:3} shows the liquid pressure $P_{\rm L}$ versus the wetting film parameter $\varepsilon$ calculated from Eqs.~(\ref{eq:B25}) and (\ref{eq:B26}) for half-slit widths $D=2.0$, $3.0$, and $\infty$, where $D=\infty$ corresponds to a sessile droplet on a single substrate. The inset shows the zero $\varepsilon_{0}(D)$ as a function of the half-slit width $D$. The vapor is undersaturated ($P_{\rm L}<0$) when $\varepsilon<\varepsilon_{0}(D)$ (Fig.~\ref{fig:1}(a)) and oversaturated ($P_{\rm L}>0$) when $\varepsilon>\varepsilon_{0}(D)$ (Fig.~\ref{fig:1}(b)).

\begin{figure}[htbp]
\begin{center}
\includegraphics[width=1.0\linewidth]{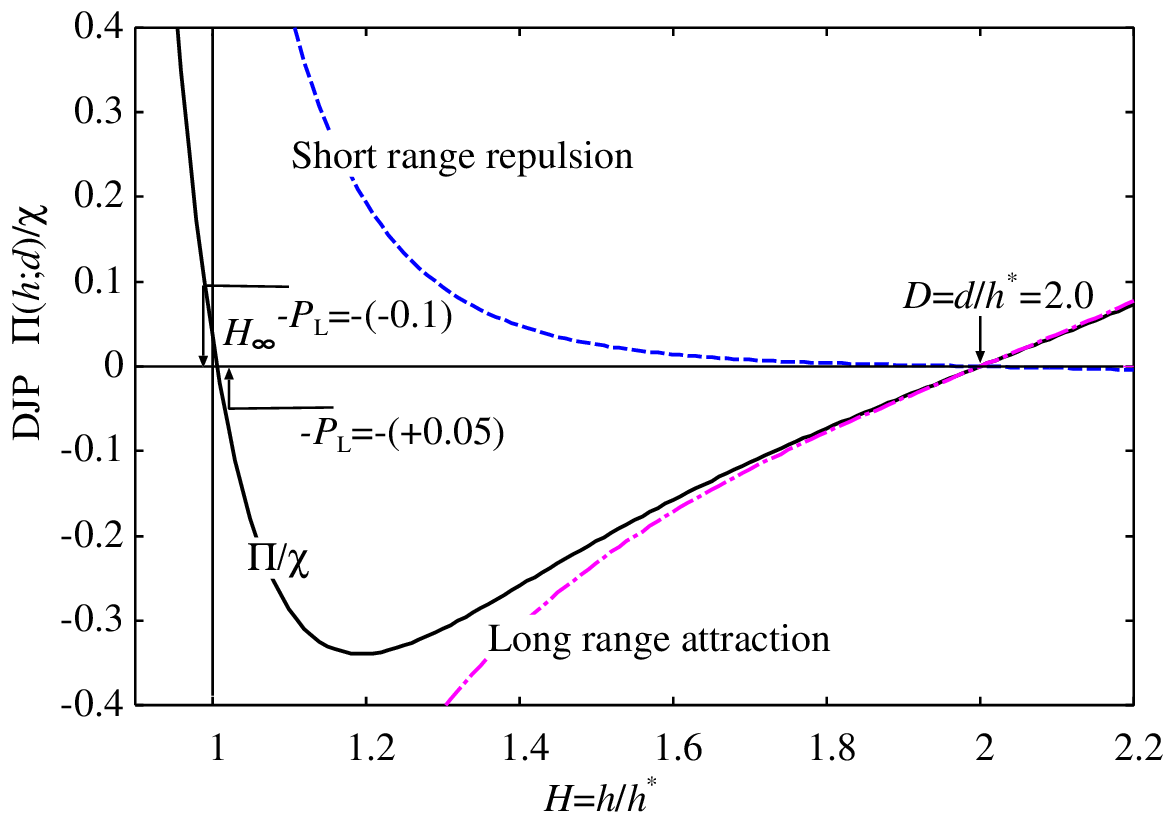}
\end{center}
\caption{
Graphical determination of the equilibrium wetting film thickness $H_{\infty} (\gtreqless 1)$ or the wetting film parameter $\varepsilon (\gtreqless 0)$ from Eq.~(\ref{eq:B7}) for $P_{\rm L}=-0.1$ (upper downward arrow) and $P_{\rm L}=+0.05$ (lower upward arrow). The three curves represent the scaled DJP ($\Pi/\chi$), its short-range repulsive part ($m=9$), and its long-range attractive part ($n=3$) from Eq.~(\ref{eq:B15}) as a function of the scaled height $H=h/h^{*}$ for $D=2.0$. The long-range attractive part alone cannot characterize the DJP near the wetting film ($H\gtrsim H_{\infty}$); the interplay between the repulsive and attractive parts is essential for determining both the wetting film thickness $H_{\infty}$ and the liquid meniscus profile $H(X)$ in this region.
}
\label{fig:3x}
\end{figure}

Figure~\ref{fig:3x} illustrates the determination of the wetting film thickness $H_{\infty}$ (or the wetting film parameter $\varepsilon$) from a given liquid pressure $P_{\rm L}$ using the DJP curve $\Pi(h;d)/\chi$ defined by Eq.~(\ref{eq:B7}). Apparently, the liquid pressure is primarily determined by the short-range repulsive part ($\propto h^{-9}$) of the DJP, while the long-range van der Waals-type attractive part ($\propto -h^{-3}$) plays a secondary role. This is reasonable because liquid pressure is generally known to be governed by the repulsive core of molecules.

Therefore, near the wetting film ($H\gtrsim H_{\infty}$), the DJP $\Pi(h;d)$, the fluid-wall interaction $V(h;d)$, and the free energies $L(h;d)$ and $B(H;D)$ cannot simply be approximated by the long-range attractive part ($\propto -h^{-3}$) or an exponential form~\cite{Zhou2024}, as is frequently done using the Hamaker constant~\cite{Keerthi2021,Neek-Amal2018,Zou2021}. The interplay between the repulsive and attractive parts of the DJP determines not only the liquid pressure and meniscus near the wetting film but also the overall meniscus morphology in extremely narrow slits ($D\lesssim 10$).

Consequently, the problem of a meniscus in a slit is completely characterized by two parameters: $\varepsilon$ and $\alpha$. The former represents the liquid pressure $P_{\rm L}$ determined by Eqs.~(\ref{eq:B25}) and (\ref{eq:B26}), while the latter represents the DJP strength via Eq.~(\ref{eq:B18}). Specifically, the liquid pressure $P_{\rm L}$ is determined by the vapor saturation level $p_{\rm V}/p_{\rm sat}$ in the slit through Eq.~(\ref{eq:B1}).

For a given pressure $P_{\rm L}$ or wetting film parameter $\varepsilon$, 
the slit width $2d$ ($2D$) is determined from the boundary condition in Eq.~(\ref{eq:B14}). 
By using Eqs.~(\ref{eq:B22}) and (\ref{eq:B26}), this condition is written in non-dimensional form as
\begin{equation}
B(D;D)= B_{\rm w}\left(D; 1+\varepsilon\right)+B_{\rm w}\left(D; 2D-1-\varepsilon\right)=2/\alpha.
\label{eq:B29}
\end{equation}

\begin{figure}[htbp]
\begin{center}
\includegraphics[width=1.0\linewidth]{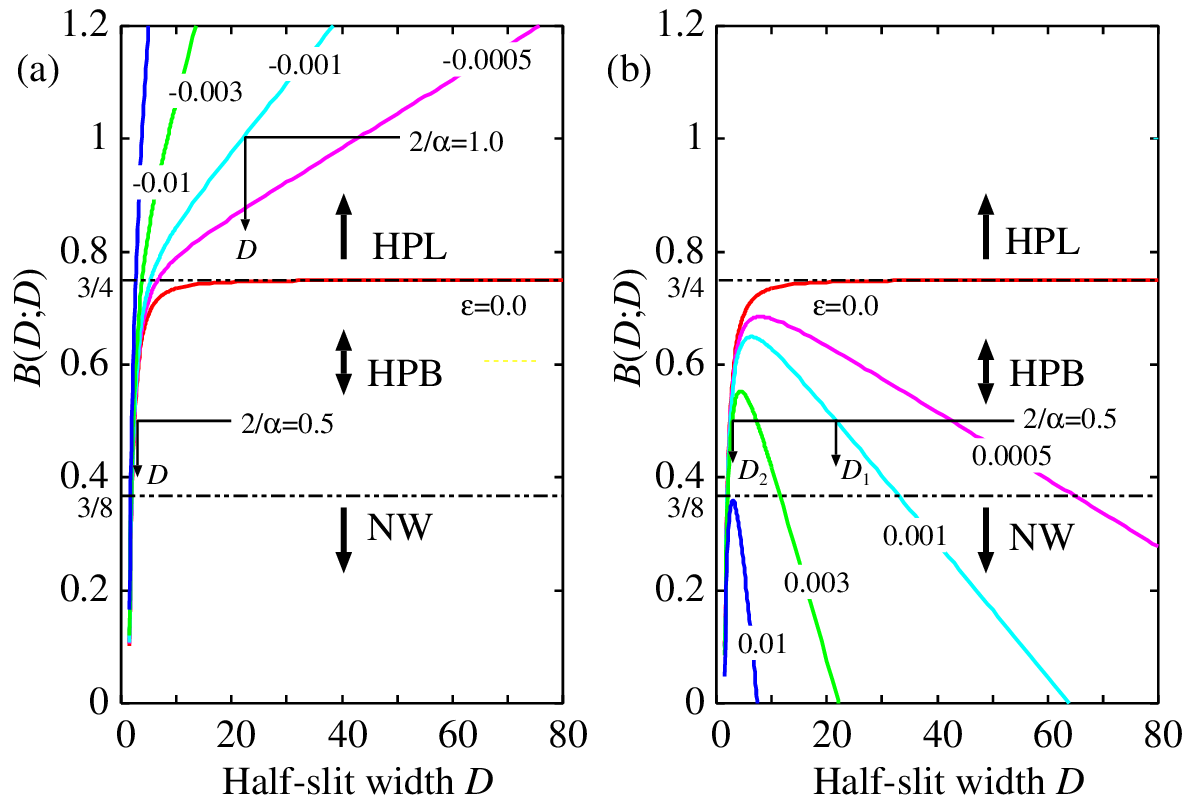}
\end{center}
\caption{
Graphical determination of the equilibrium half-slit width $D$ from Eq.~(\ref{eq:B29}). 
(a) Cases for $2/\alpha=1.0$ ($\alpha=2.0$, HPL) and $2/\alpha=0.5$ ($\alpha=4.0$, HPB) when $\varepsilon<0$ (undersaturated vapor with $P_{\rm L}<0$). 
(b) Two solutions $D_{1}$ and $D_{2}$ for $2/\alpha=0.5$ (HPB) when $\varepsilon>0$ ($P_{\rm L}>0$ or $P_{\rm L}<0$). 
$B(D;D)$ is plotted for several values of $\varepsilon$ indicated in the figures. 
An equilibrium solution $D$ always exists for the former case in (a), regardless of the value of $2/\alpha$, meaning that a solution always exists not only in HPL but also in HPB and NW slits. 
In contrast, for the latter case in (b), two solutions $D_{1}$ and $D_{2}$ exist only when $2/\alpha < 3/4$, which corresponds to HPB or NW slits. 
The boundary $\varepsilon=0$ is singular, where the solution for $D$ exists only for HPB and NW slits, and $D\rightarrow\infty$ as $\alpha\rightarrow 3/4^{-}$, representing bulk coexistence along a flat interface.
}
\label{fig:4}
\end{figure}

Figure~\ref{fig:4} illustrates the graphical determination of the equilibrium half-slit width $D$ from the DJP strength $\alpha$ using Eq.~(\ref{eq:B29}). 
When $\varepsilon \le 0$, as shown in Fig.~\ref{fig:4}(a), the liquid pressure is negative ($P_{\rm L}<0$) because $\varepsilon < \varepsilon_{0}(D) \sim 0$. 
The equilibrium half-slit width $D$ can exist not only in HPL slits ($2/\alpha > 3/4 = 0.75$) but also in HPB slits ($3/8 < 2/\alpha < 3/4$) or even in NW slits ($0 < 2/\alpha < 3/8 = 0.375$). 
Thus, this scenario differs from that at the macroscale shown in Fig.~\ref{fig:1}(a), where the meniscus exists only in HPL slits. 
The slit width $2D$ is wider for HPL slits, which is determined mainly by the attractive van der Waals part ($\propto -1/h^{3}$) of the DJP. 
In contrast, it is narrower for HPB and NW slits, which is determined mainly by the repulsive part ($\propto 1/h^{9}$) of the DJP (see Fig.~\ref{fig:3x}).

When $\varepsilon=0$ in Figs.~\ref{fig:4}(a) and (b), the solution $D$ exists only in HPB and NW slits ($2/\alpha \le 3/4$). 
In this case, $D \rightarrow \infty$ as the HPL-HPB boundary is approached from below ($2/\alpha \rightarrow 3/4^{-}$). 
Then, the macroscopic contact angle is $90^{\circ}$ and $\varepsilon(D \rightarrow \infty) = 0$ (see Eq.~(\ref{eq:B28})), so that the liquid pressure becomes $P_{\rm L} = 0$ (Fig.~\ref{fig:3}). 
The meniscus is flat and infinite, representing the liquid-vapor coexistence along a flat interface between infinite bulk fluids.

When $\varepsilon \ge 0$, as shown in Fig.~\ref{fig:4}(b), the equilibrium half-slit width can exist only in HPB and NW slits ($0 < 2/\alpha < 3/4$). 
In this case, there are two equilibrium half-slit widths, $D_{1}$ and $D_{2}$ ($D_{2} < D_{1}$). Since the slit wall cannot move freely, there is no change driven by the free energy difference from the wide ($D_1$) slit to the narrow ($D_2$) slit, or vice versa.
The liquid pressure is mostly positive ($P_{\rm L} \ge 0$) for $\varepsilon \ge \varepsilon_{0}(D_{1,2})$, but it becomes negative when the narrower half-slit width $D_{2}$ becomes so small that $0 \le \varepsilon \le \varepsilon_{0}(D_{2})$. 
Since the half-slit width, and consequently the meniscus, can exist only in HPB and NW slits, this scenario is similar to that at the macroscale shown in Fig.~\ref{fig:1}(b). 
Here again, the wider half-slit width $D_{1}$ is determined mainly by the attractive van der Waals part ($\propto -1/h^{3}$) of the DJP, whereas the narrower width $D_{2}$ is determined mainly by the repulsive part ($\propto 1/h^{9}$) (see Fig.~\ref{fig:3x}).

\begin{figure}[htbp]
\begin{center}
\includegraphics[width=1.0\linewidth]{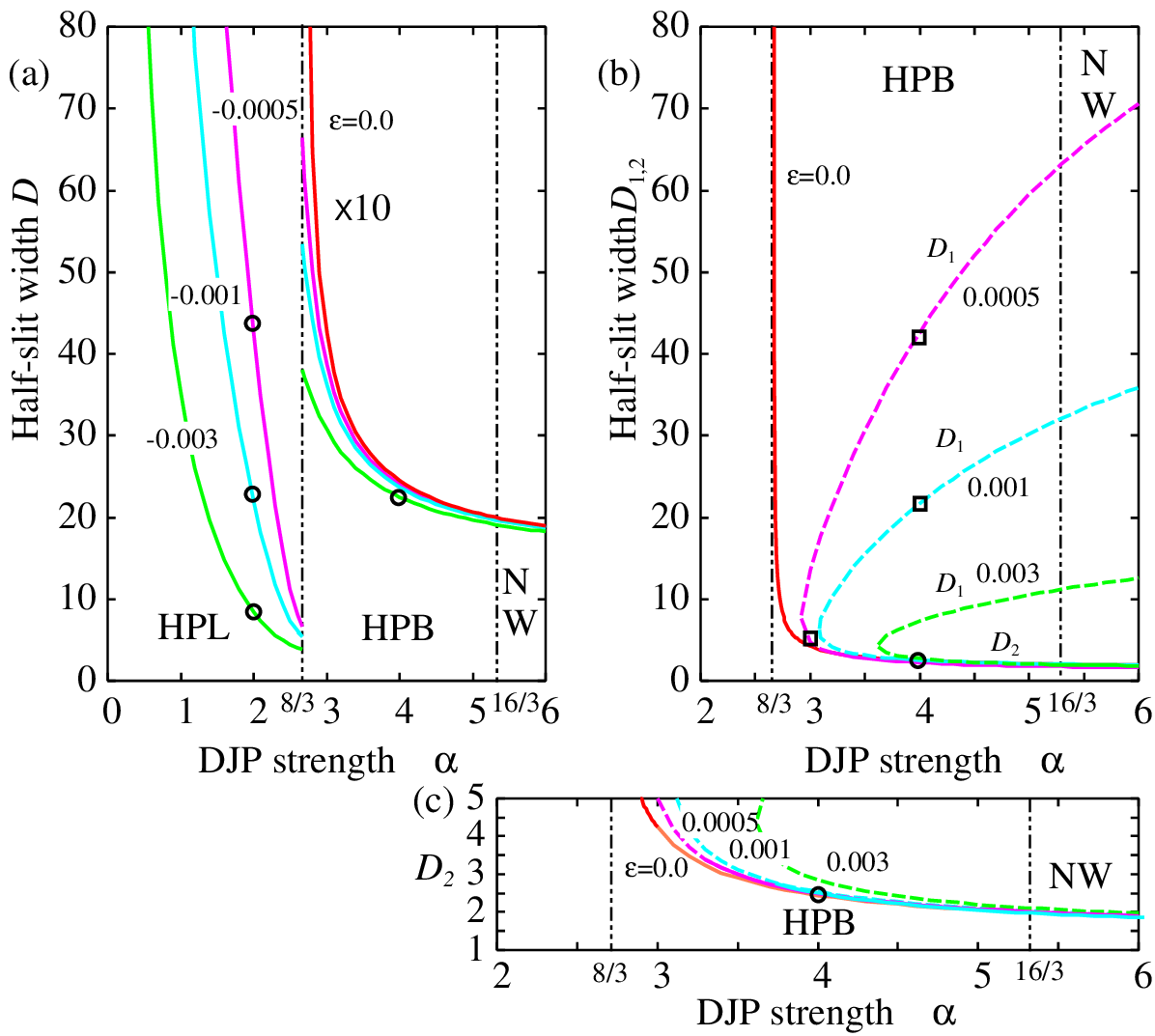}
\end{center}
\caption{
(a) Equilibrium half-slit width $D$ (solid lines) determined from the procedure illustrated in Fig.~\ref{fig:4}(a) for several values of $\varepsilon \le 0$ indicated in the figure when $P_{\rm L}<0$ in an undersaturated vapor. 
(b) Equilibrium half-slit width $D_{1}$ (upper branch) and (c) $D_{2}$ (lower branch) determined from the procedure illustrated in Fig.~\ref{fig:4}(b) for several values of $\varepsilon \ge 0$. 
The dashed lines for $D_{1}$ and $D_{2}$ correspond to $P_{\rm L}>0$ in an oversaturated vapor. 
The solid lines for the bottom of $D_{2}$ in (c) belong to the undersaturated vapor region with $P_{\rm L}<0$ when $\varepsilon < \varepsilon_{0}(D_{2})$. 
In panel (a), the equilibrium half-slit width $D$ exists not only in HPL slits ($\alpha \le 8/3$) but also in HPB and NW slits ($\alpha \ge 8/3$), whereas in panels (b) and (c), $D_{1}$ and $D_{2}$ exist only in HPB and NW slits. 
When $\varepsilon=0$ ($P_{\rm L}=0$) in panels (a), (b), and (c) (see also Figs.~\ref{fig:4}(a) and (b)), the solution exists only for HPB and NW slits with $\alpha \ge 8/3$, and $D \rightarrow \infty$ as $\alpha \rightarrow 8/3^{+}$, as already discussed in Fig.~\ref{fig:4}.  In panel (a), circular symbols denote slit widths with concave meniscus and negative pressures ($P_{\rm L}<0$), as illustrated in Fig.~\ref{fig:6}(a) and (b).
In panel (b), the square symbols denote slit widths with convex meniscus and positive pressure ($P_{\rm L}>0$), as illustrated in Fig.~\ref{fig:7}(a) and (b). Meanwhile, the circular symbols in panels (b) and (c) represent the slit width with concave meniscus and negative pressure ($P_{\rm L}<0$), as depicted in Fig.~\ref{fig:7}(b).
}
\label{fig:5}
\end{figure}

Figure~\ref{fig:5}(a) shows the equilibrium half-slit width $D$ for $\varepsilon \le 0$ as a function of the DJP strength parameter $\alpha$, obtained using the procedure illustrated in Fig.~\ref{fig:4}(a). 
The equilibrium half-slit width $D$ exists for any DJP strength $\alpha$ beyond the HPL-HPB boundary ($\alpha = 8/3$) when $\varepsilon < 0 \le \varepsilon_{0}(D)$ (see Fig.~\ref{fig:3}). 
In this case, the vapor is undersaturated and the liquid pressure is negative ($P_{\rm L} < 0$). 
Therefore, this scenario contradicts the prediction of the macroscopic picture shown in Fig.~\ref{fig:1}(a), where only HPL slits can support a liquid meniscus. 
The half-slit width for $\varepsilon = 0$ is singular and exists only for HPB and NW slits ($\alpha \le 8/3$), as explained in Fig.~\ref{fig:4}.

Figures~\ref{fig:5}(b) and (c) show the equilibrium half-slit widths $D_{1}$ and $D_{2}$ (see Fig.~\ref{fig:3}) for $\varepsilon \ge 0$, obtained using the procedure illustrated in Fig.~\ref{fig:4}(b). 
These equilibrium slit widths exist only for DJP strengths $\alpha > 8/3$, which correspond to HPB and NW slits. 
This behavior partly agrees with the macroscopic picture shown in Fig.~\ref{fig:1}(b). 
The upper branch $D_{1}$ corresponds to a $convex$ meniscus  ($P_{\rm L} > 0$) with an overhang similar to that of a sessile droplet on a HPB substrate~\cite{Iwamatsu2026}. 
The lower branch $D_{2}$ corresponds to a narrow, nanometer-scale slit ($D \ll 10$). The upper part of the lower  branch $D_{2}$ in Fig.~\ref{fig:5}(c) corresponds to a $convex$ meniscus ($P_{\rm L} > 0$), 
while the lower part belongs to the negative-pressure region ($P_{\rm L} < 0$) in an undersaturated vapor because $\varepsilon < \varepsilon_{0}(D_{2})$ (see Fig.~{eq:B30}) and corresponds to a $concave$ meniscus.

Finally, we consider the morphology of the liquid meniscus. 
When the vapor saturation level $p_{\rm V}/p_{\rm sat}$ is fixed, the liquid pressure $P_{\rm L}$ is determined via Eq.~(\ref{eq:B1}), and the wetting parameter $\varepsilon$ is obtained from Eqs.~(\ref{eq:B25}) and (\ref{eq:B26}) (see Fig.~\ref{fig:3x}). 
Then, the equilibrium half-slit width $D$ is found from the wetting film parameter $\varepsilon$ and the DJP strength $\alpha$ through Eq.~(\ref{eq:B29}) (see Figs.~\ref{fig:4} and \ref{fig:5}). 
The resulting morphology is determined by solving Eq.~(\ref{eq:B21}) numerically~\cite{Iwamatsu2026} with the boundary condition given in Eq.~(\ref{eq:B13}).

When $\varepsilon < 0$, the vapor is undersaturated, and the liquid pressure becomes negative $P_{\rm L}<0$, as illustrated in Fig.~\ref{fig:3}. Under this condition, Eq. (\ref{eq:B10}) indicates that the meniscus at the midplane $h=d$ is concave because $r<0$. This behavior occurs not only in HPL slits but also in HPB and NW slits, as demonstrated in Figs. \ref{fig:4}(a) and \ref{fig:5}(a). Conversely, when $\varepsilon>0$, the vapor is oversaturated with $P_{\rm L}<0$ if $\varepsilon>\varepsilon_{0}$, but remains undersaturated with $P_{\rm L}<0$ if $\varepsilon<\varepsilon_{0}$ (Fig.~\ref{fig:3}). In the former case, the meniscus at the midplane is convex because $r>0$ (Eq. (\ref{eq:B10})), whereas it is concave in the latter case. These two distinct regimes appear exclusively in HPB and NW slits, as shown in Figs. \ref{fig:4}(b) and \ref{fig:5}(b). Nevertheless, the global morphology of the meniscus can only be determined through the numerical solution of Eq. (\ref{eq:B21}).

First, we examine the concave meniscus for $\varepsilon < 0$ in an undersaturated vapor ($P_{\rm L} < 0$) in both HPL and HPB slits. 
This problem is closely related to wicking and capillary imbibition in nanoslits and nanocapillaries. 
The liquid will be sucked from the reservoir at bulk liquid-vapor coexistence by the negative pressure $P_{\rm L} < 0$ (see Fig.~\ref{fig:1}(a))~\cite{Wheeler2008,Vincent2016}. 
In this case, $dH/dX < 0$ for all $X > 0$, from the slit centerline at $H = D$ down to the wetting film at $H = H_{\infty}$. 
Note that we consider only the lower half of the meniscus.

\begin{figure}[htbp]
\begin{center}
\includegraphics[width=1.0\linewidth]{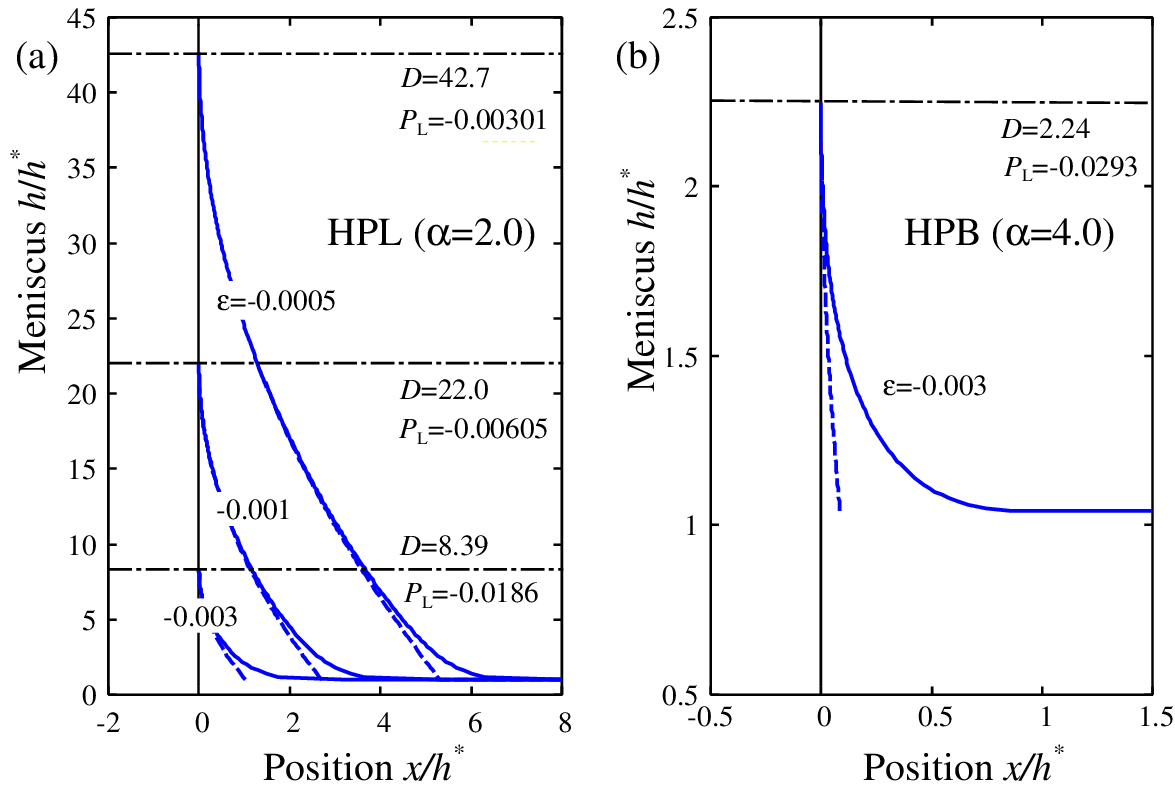}
\end{center}
\caption{
Lower half of the liquid meniscus in an undersaturated vapor for several values of $\varepsilon < 0$ indicated in the figure. The vertical axis represents $h/h^{*}=H$, while the horizontal axis represents $x/h^{*}=X/\sqrt{\alpha}$. 
The equilibrium half-slit width $D$ (circular symbols in Fig.~\ref{fig:5}(a)) and the negative liquid pressure $P_{\rm L}<0$ are also provided in the figures. 
(a) Concave menisci in HPL slits with $\alpha=2.0$ ($\theta_{\rm m}=75.5^{\circ}$ from Eq.~(\ref{eq:B20})), and (b) concave menisci in HPB slits with $\alpha=4.0$ ($\theta_{\rm m}=120^{\circ}$). 
A concave meniscus and a negative pressure can be realized even in the HPB slits in (b). 
The dashed lines indicate the cylindrical menisci whose radii of curvature are determined from Eq.~(\ref{eq:B10}). 
This approximation is reasonable for the menisci in the HPL slits in (a), but it fails for those in the HPB slits in (b).
}
\label{fig:6}
\end{figure}

Figure~\ref{fig:6} shows the bridge-shaped meniscus for $\varepsilon < 0$ in an undersaturated vapor with a negative liquid pressure $P_{\rm L}<0$ ($\Delta p_{\rm L}<0$).  The half-slit width $D$ is calculated from Eq. (\ref{eq:B29}) and marked with circular symbols in Fig.~\ref{fig:5}(a), whereas the liquid pressure $P_{\rm L}$ is determined using Eq. (\ref{eq:B25}) based on the specified half-slit width $D$.
The local radius of curvature $r$ in Eq.~(\ref{eq:B9}) is always negative ($r < 0$), so the meniscus is always concave and does not depend on whether the slit is HPL [Fig.~\ref{fig:6}(a)] or HPB [Fig.~\ref{fig:6}(b)]. 
Apparently, a similar concave meniscus is also possible in NW slits, as anticipated from Fig.~\ref{fig:5}(a). 
Therefore, in contrast to the classical picture shown in Fig.~\ref{fig:1}(a), a concave meniscus can be supported and a negative liquid pressure can be realized even in HPB and NW slits when the half-slit width $D$ is very narrow (see Fig.~\ref{fig:5}(a)). 
This implies that spontaneous imbibition and wicking are possible even in nanoscale HPB and NW slits.

A qualitative understanding of the meniscus morphology is possible using Eq.~(\ref{eq:B9}). 
In this case (Fig.~\ref{fig:6}), the meniscus at the slit centerline ($H=D$) is concave ($r<0$), with its radius $r$ given by Eq.~(\ref{eq:B10}) since $\Pi(D;D)=0$ in Eq.~(\ref{eq:B9}) owing to Eq.~(\ref{eq:B5}). 
However, near the wetting film ($H \gtrsim H_{\infty}$), the DJP becomes mostly positive (see Fig.~\ref{fig:3x} for $P_{\rm L}=-0.1$) because $\Pi(H;D) \simeq \Pi(H_{\infty};D) = -\Delta p_{\rm L} > 0$ from Eq.~(\ref{eq:B7}). 
Then, the local radius of curvature $r$ remains negative (concave), but its absolute value becomes larger according to Eq.~(\ref{eq:B9}) as the negative pressure from the DJP, $-\Pi(H;D) < 0$, becomes dominant. 
Consequently, the meniscus must remain concave from the slit centerline at $H=D$ down to the wetting film at $H=H_{\infty}$.

In previous works~\cite{Pekker2022,Iwamatsu2026}, the contact angle of a sessile droplet was mathematically defined as the slope of the meniscus at the inflection point, where $d^{2}H/dX^{2}=0$. 
However, the bridge-shaped meniscus is always concave when $\varepsilon < 0$, meaning that no such inflection point exists. 
Thus, the only way to define the contact angle is to extrapolate an approximately circular meniscus, with its radius calculated from Eq.~(\ref{eq:B10}), from the slit centerline down to the wetting film~\cite{Pekker2024}. 
In Fig.~\ref{fig:6}, these circular menisci are also displayed. 
The contact angles calculated from the circular menisci are $\theta=75.5^{\circ}$, $75.3^{\circ}$, and $74.2^{\circ}$ for $\varepsilon=-0.0005$, $-0.001$, and $-0.003$, respectively. 
These values compare favorably with the macroscopic contact angle $\theta_{\rm m}=75.5^{\circ}$ obtained from Eq.~(\ref{eq:B20}) (see Fig.~\ref{fig:2}). 
While the circular meniscus serves as a good approximation in the HPL slits shown in Fig.~\ref{fig:6}(a), the contact angle of $\theta=81.9^{\circ}$ obtained from the circular meniscus for $\varepsilon=-0.003$ in Fig.~\ref{fig:6}(b) fails completely for the HPB slit, where $\theta_{\rm m}=120^{\circ}$. 
This clearly demonstrates the breakdown of the macroscale picture [Fig.~\ref{fig:1}(a)] at the nanoscale.

\begin{figure}[htbp]
\begin{center}
\includegraphics[width=1.0\linewidth]{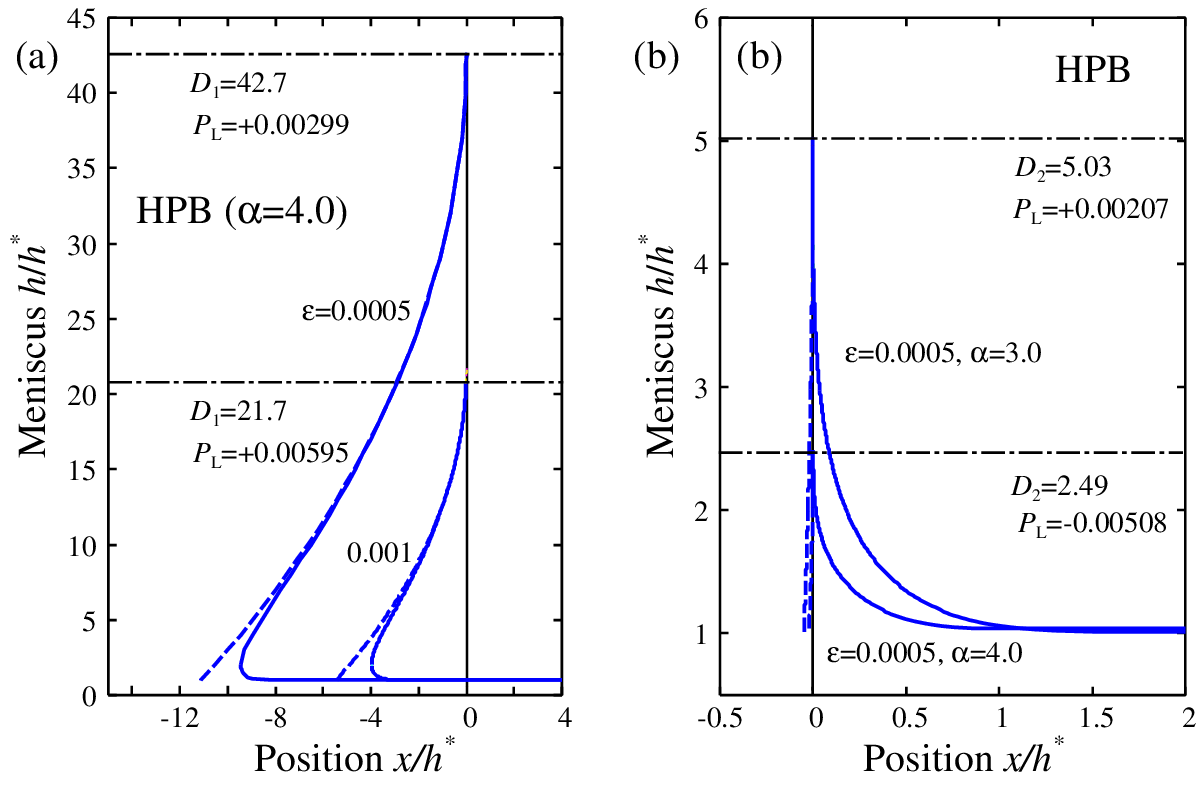}
\end{center}
\caption{
Liquid meniscus in an HPB slit for several values of $\varepsilon>0$ indicated in the figure. (a) Convex menisci near the slit centerline with an overhang, alongside concave menisci near the wetting film, in a wide slit ($D_{1}$) (two upper square symbols in Fig.~\ref{fig:5}(b)) with $\alpha=4.0$ and $\theta_{\rm m}=120^{\circ}$ under an oversaturated vapor and a positive liquid pressure ($P_{\rm L}>0$). The equilibrium half-slit width $D_{1}$ and $P_{\rm L}$ are provided in the figure. The meniscus exhibits an overhang similar to that of a sessile droplet on an HPB substrate~\cite{Iwamatsu2026}. (b) Convex meniscus in a narrower HPB slit ($D_{2}$) (a lower square symbol in Fig.~\ref{fig:5}(b)) under an oversaturated vapor with $P_{\rm L}>0$ (upper curve: $\alpha=3.0$, $\theta_{\rm m}=97.2^{\circ}$), and concave meniscus (circular symbols in Fig.~\ref{fig:5}(b) and (c)) under an undersaturated vapor with $P_{\rm L}<0$ (lower curve: $\alpha=4.0$, $\theta_{\rm m}=120^{\circ}$), where $0<\varepsilon<\varepsilon_{0}\left(D_{2}\right)$ (see Fig.~\ref{fig:3}). Dashed lines show the cylindrical menisci whose radii of curvature are determined from Eq.~(\ref{eq:B10}). This approximation is reasonable for the convex menisci with an overhang in (a), but fails for the menisci in (b).
}
\label{fig:7}
\end{figure}

Figure~\ref{fig:7} shows the bridge-shaped meniscus when $\varepsilon>0$. In this case, a meniscus can exist only in HPB and NW slits, where Eq.~(\ref{eq:B29}) has two solutions, $D_{1}$ and $D_{2}$ ($<D_{1}$) (Figs.~\ref{fig:4}(b) and \ref{fig:5}(b)).  Incidentally, the stability of the meniscus, as calculated by the AYL equation (\ref{eq:B6}), has already been well documented~\cite{Starov2009}.  The half-slit widths $D_{1}$ and $D_{2}$ are calculated from Eq.~(\ref{eq:B29}) and marked with square and circular symbols in Fig.~\ref{fig:5}(b), whereas the liquid pressure $P_{\rm L}$ is determined using Eq.~(\ref{eq:B25}) based on the specified half-slit width $D_{1}$ or $D_{2}$.  In the wide slit $D_{1}$ shown in Fig.~\ref{fig:7}(a), the pressure is positive ($P_{\rm L}>0$) and the vapor is oversaturated. The bridge-shaped meniscus resembles that of a sessile droplet on an HPB substrate with an overhang~\cite{Iwamatsu2026}, exhibiting a contact angle larger than $90^{\circ}$. The neck position $H_{1}$ of the overhang ($dH/dX\rightarrow +\infty$) is determined from Eq.~(\ref{eq:B11}) or (\ref{eq:B21}) by
\begin{equation}
B(H;D_{1})=2/\alpha.
\label{eq:YY2}
\end{equation} 
This equation yields two solutions: $H=D_{1}$ from Eq.~(\ref{eq:B29}) and $H=H_{1}$ ($<D_{1}$). The numerical procedure to solve Eq.~(\ref{eq:B21}) is analogous to that for a sessile droplet~\cite{Iwamatsu2026}.

In Fig.~\ref{fig:7}(a), the meniscus at the slit centerline ($h=d$) is convex ($r>0$), and its radius $r$ is given by Eq.~(\ref{eq:B10}) due to Eqs.~(\ref{eq:B5}) and (\ref{eq:B9}) along with $\Delta p_{\rm L}>0$. However, near the wetting film ($H\gtrsim H_{\infty}$), the negative DJP becomes dominant since $\Pi(h;d)\simeq\Pi(h_{\infty};d)=-\Delta p_{\rm L}<0$ (see Fig.~\ref{fig:3x} for $P_{\rm L}=+0.05$). Consequently, the sign of the local radius $r$ changes from positive ($r>0$, convex) to negative ($r<0$, concave) to counteract the strong positive DJP contribution $-\Pi(h;d)>0$ and maintain a constant total pressure $\Delta p_{\rm L}>0$ in Eq.~(\ref{eq:B9}). The meniscus then exhibits a typical overhang, transitioning from convex to concave curvature on the HPB wall~\cite{Iwamatsu2026}.

Figure~\ref{fig:7}(b) shows the bridge-shaped meniscus in a narrow slit $D_{2}$. The pressure is positive ($P_{\rm L}>0$) for the wider case ($D_{2}=5.03$), but becomes negative ($P_{\rm L}<0$) for the narrower one ($D_{2}=2.49$) where $\varepsilon_{0}\left(D_{2}\right)\ge \varepsilon>0$ is satisfied (see Fig.~\ref{fig:3}). Therefore, the meniscus of the former corresponds to that in an oversaturated vapor, showing a slight overhang similar to that in Fig.~\ref{fig:7}(a). However, this overhang is too subtle to be visually discerned. In contrast, the meniscus for the narrower slit ($D_{2}=2.49$) describes that in an undersaturated vapor, which belongs to the same class as that in Fig.~\ref{fig:6}(b).

The contact angles calculated from the circular meniscus in Fig.~\ref{fig:7}(a) are both $\theta=120^{\circ}$ for $\varepsilon=+0.0005$ and $+0.001$, which agree well with $\theta_{\rm m}=120^{\circ}$. However, the circular approximation completely fails for Fig.~\ref{fig:7}(b). The contact angles $\theta=91.4^{\circ}$ and $91.7^{\circ}$ deviate significantly from $\theta_{\rm m}=97.2^{\circ}$ and $120^{\circ}$ for $\alpha=3.0$ and $4.0$, respectively. Here, again, the DJP effect is so strong in the narrow nanoscale slits shown in Fig.~\ref{fig:7}(b) that the classical picture in Fig.~\ref{fig:1}(b) is inapplicable.

In this section, rigorous calculations using a simplified DJP model demonstrate that the classical picture shown in Fig.~\ref{fig:1} does not always hold due to the strong DJP effect near the wall. In particular, a negative liquid pressure and a concave meniscus can be realized not only in HPL slits but also in nanoscale HPB and NW slits. Consequently, nanoscale HPB and NW slits are potential components for various nanofluidic devices.

The conclusion in this section is derived from the simplified DJP model in Eq.~(\ref{eq:B15}). Although a more complex and realistic DJP~\cite{Boinovich2011,Luengo-Marquez2022} would be preferable for quantitative studies, various oscillatory DJPs have been suggested based on the density layering near the wall for atomic fluids~\cite{Hughes2017,Luengo-Marquez2022} and for liquids containing dispersed nanoparticles, known as nanofluids~\cite{Wu2022, Peng2024}. However, most DJPs deduced from Monte Carlo or molecular dynamics simulations~\cite{Herring2010,MacDowell2014}, density functional calculations~\cite{Nold2014,Hughes2015}, and first-principles calculations~\cite{Boinovich2011,Luengo-Marquez2022} consist of featureless long-range attractive and short-range repulsive components similar to Eq.~(\ref{eq:B15}); they do not exhibit noticeable oscillation even when density layering occurs. Furthermore, DJP reports on hydrophobic substrates are extremely scarce~\cite{Nold2015}.  Given this limited data, the simple generic model in Eq.~(\ref{eq:B15}) with a minimum number of parameters represents a reasonable choice for theoretical modeling and qualitative analysis. The main conclusion would remain unchanged even if a more accurate DJP composed of these standard components were employed.

\section{\label{sec:sec4}Conclusion and Discussion}

In this study, we investigated the influence of disjoining pressure (DJP) on the morphology of a liquid meniscus in hydrophilic (HPL), hydrophobic (HPB), and non-wetting (NW) slits using the augmented Young-Laplace equation with a simplified DJP model~\cite{Iwamatsu2026,Pekker2022,Pekker2024}. Our primary interest was the behavior of these slits at the nanoscale. In contrast to the macroscopic picture, we found that nanoscale HPB and NW slits can support a concave meniscus and a negative liquid pressure. Consequently, HPB and NW slits exhibit HPL-like behavior at the nanoscale. This is in accord with our previous conclusion on sessile droplets~\cite{Iwamatsu2026}, where HPL characteristics with a contact angle smaller than $90^{\circ}$ appear even on HPB and NW substrates for nanoscale droplets. We would like to emphasize that our results are completely new and different from previous studies, which only considered fluid transport by assuming the wall wettability (contact angle) of the nano-slits was the same as that at the macroscale~\cite{Joly2011,Oyarzua2015,Zou2021,Heiranian2022,Zhou2024}.

Our findings support recent experimental and theoretical studies~\cite{vanHonschoten2010,Radha2016,Neek-Amal2018,Zou2021,Keerthi2021,Zhou2024} that emphasize the importance of DJP in the thermodynamics and fluid mechanics of nanoconfined fluids. We further demonstrated that the delicate balance between the long-range attractive and short-range repulsive components of the DJP is crucial for understanding fluid physics in nanoscale slits, where the entire liquid volume is influenced by both walls. However, applying this to specific materials requires establishing a more refined DJP model~\cite{Gravelle2016,Yang2020,Wang2025,MacDowell2026} tailored to each system. Similarly, a direct assessment of our theoretical results via atomistic simulations remains challenging because the relationship between molecular interactions and the DJP is not fully understood~\cite{Henderson2011,Nold2015,Hughes2015}.

There are several extensions and applications of our results to more complex problems, such as asymmetric slits with different wettability and wall roughness, chemical heterogeneity, and geometric gradients of non-parallel walls.  These problems also require the appropriate DJP, which awaits an extension of the DJP concept to non-homogeneous substrates.  Furthermore, the size scale of each real problem must be specified.  Nevertheless, the insights gained in this study will be valuable for future fundamental research on nanoscale fluids and the development of nanofluidic devices.


\section*{Author Declarations}
\subsection*{Conflict of interest}
The author declares no conflict of interest.

\section*{Data Availability Statement}
The data that support the findings of this study are available from the author upon reasonable request.

\bibliography{POF26V2arX}

\end{document}